\documentclass[nofootinbib,aps,pra,superscriptaddress,reprint]{revtex4-2}
\usepackage{amsmath,amsthm,amsfonts,amssymb}
\usepackage{newtx}
\usepackage{graphicx}
\usepackage{bm}
\usepackage{braket} 
\usepackage{fancyhdr}
\usepackage{soul} 
\usepackage{times} 
\usepackage{color} 
\usepackage{polyglossia}
\usepackage{booktabs,multirow,bbding} 
\setmainlanguage{english}

\usepackage[colorlinks,linkcolor=blue,anchorcolor=blue,citecolor=blue,urlcolor=black]{hyperref}
\newcommand{\bigchi}{\makebox{\large\ensuremath{\chi}}}
\DeclareMathAlphabet{\mathcal}{OMS}{cmsy}{m}{n}

\newcommand{\mr}{\mathrm}

\makeatletter
\newcommand{\extp}{\@ifnextchar^\@extp{\@extp^{\,}}}
\def\@extp^#1{\mathop{\bigwedge\nolimits^{\!#1}}}
\makeatother

\theoremstyle{thmstyleone}%
\newtheorem{theorem}{Theorem}%
\newtheorem{corollary}{Corollary}%

\begin{document}

\title{Characteristic-function framework for arbitrary ladder-operator operations in continuous-variable teleportation}

	\date{\today}

\author{Mingjian He}
\email{mingjian.he@ccnu.edu.cn}

\author{Shouyin Liu}
\email{syliu@ccnu.edu.cn}
\affiliation{College of Physical Science and Technology,\\
	Central China Normal University, Wuhan, Hubei 430079, China.}

\begin{abstract}
Continuous-variable teleportation over long-distance links is limited by loss accumulated during distribution. We develop a characteristic-function framework for general non-Gaussian operations, that is, arbitrary polynomials in the ladder operators applied to a zero-mean Gaussian state. The operated state is a Gaussian multiplied by a polynomial, and the fidelity becomes a finite sum of Gaussian moments, without numerical quadrature or Fock-space truncation. Applied to the Vaidman--Braunstein--Kimble protocol with a lossy two-mode squeezed vacuum resource, the framework shows that adding more ladder operations raises the mean photon number but scales the photon-number distribution suboptimally, so the fidelity gain is limited. The same framework makes the truncated noiseless linear amplifier analyzable. A small order saturates at small gain while a larger gain needs a higher order, and under loss the optimal squeezing decreases with the gain. Notably, the fidelity gain is not determined by the mean photon number alone. In the families examined, operations that retain the vacuum component perform better.
\end{abstract}

\maketitle

\thispagestyle{fancy}
\pagestyle{fancy}
\renewcommand{\headrulewidth}{0pt}
\section{Introduction}\label{sec1}

Distribution of continuous variable states over long-range lossy links is no longer hypothetical. Teleportation has been demonstrated over fibre and free-space channels \cite{yonezawa2004demonstration,jin2010experimental,ma2012quantum} and between ground and satellite \cite{ren2017ground,lagorivera2023long,zhao2023enhancing,gonzalezraya2024satellite}. 
Finite squeezing already keeps the fidelity of a two-mode squeezed vacuum (TMSV) resource below unity. At long distance, however, loss accumulated in the links becomes the dominant limitation. The useful range of the protocol is therefore set by the loss rather than by the source quality.

Several strategies have been developed against this loss. Entanglement distillation concentrates the entanglement of several degraded copies into fewer, stronger pairs \cite{lund2009continuous,zhang2010distillation,seshadreesan2019continuous}. The procedure is probabilistic and consumes many copies. Noiseless linear amplification works at the receiving end. The gain acts on the noise added by the channel as well as on the signal. To avoid over-amplifying this noise, the sender lowers the initial squeezing. The two steps together give the link an effectively lower loss. The gain is paid for by a reduced success probability \cite{ralph2009nondeterministic,gagatsos2014heralded,zhang2018photon}.

These strategies rely on non-Gaussian resources or operations. 
In noiseless linear amplification, the non-Gaussian element enters through the heralding mechanism or the resource used to implement the amplifier. This reliance reflects a general limitation of Gaussian processing. Gaussian operations cannot distill the entanglement of Gaussian states \cite{eisert2002distilling}. A protocol built only from Gaussian states, Gaussian operations and Gaussian measurements can be simulated efficiently on a classical computer \cite{bartlett2002efficient}. States with a non-negative Wigner function likewise admit an efficient classical description. 
A computational advantage requires Wigner negativity \cite{mari2012positive}. 

This paper does not pursue computational advantage. We hold the teleportation protocol fixed and ask how the choice of non-Gaussian operation affects its fidelity.
The elementary operations are photon subtraction $\hat{a}$ and photon addition $\hat{a}^{\dagger}$. Practical protocols generally use either of the operations, or a combination of the two. Examples include a cascaded or alternating sequence, a coherent superposition, and a product acting on several modes at once.

Teleportation studies have examined several classes of non-Gaussian enhancement. 
Single-step conditional operations have been studied through photon subtraction, photon addition and fixed multiphoton variants \cite{cochrane2002teleportation,yang2009entanglement,wang2015continuous,arora2025continuous}. 
Coherent superpositions of non-Gaussian resources include squeezed Bell-like states \cite{dellanno2007continuous}, cat-like states \cite{dellanno2010realistic}, and non-local multi-mode operations \cite{song2026enhancing}, of which photon-added and photon-subtracted resources are special cases.
Cascaded or repeated operations have used prescribed orderings and a fixed number of stages \cite{hu2017continuous,guerrini2023photon,giani2026unveiling}. Other approaches use quantum-optical catalysis, beam-splitter-generated resources, cubic phase gates, or filtering of Bell-measurement records \cite{xu2015enhancing,bose2021analysis,zinatullin2023teleportation,fiurasek2024analysis,cho2026universality}. The filtering schemes act on measurement records rather than on the resource state. 
Conditional schemes often raise the fidelity at the price of a reduced success probability \cite{kumar2023success}. 

In each case, the operation is chosen from a prescribed family and its complexity is fixed at the outset. Existing comparisons are therefore restricted to selected operations or fixed families. It remains unclear whether a more complex operation is always a better one. Answering this question calls for an exact description of the operated state that is valid for an arbitrary polynomial in the ladder operators.

For an un-operated TMSV resource, the teleportation channel is Gaussian. Its action on the input reduces to the addition of a fixed noise matrix to the covariance matrix. The output therefore stays Gaussian, and the fidelity is fixed by the added noise alone. This Gaussian picture fails once a non-Gaussian operation is applied to the resource. The covariance matrix is then no longer a sufficient description. The characteristic function (CF) retains a complete description of the state.

In the representation introduced by Marian et al.~\cite{marian2006continuous}, the teleportation channel acts on the CF of the input by multiplication.
The protocol is thereby characterized by a response function that does not depend on the input state. 
The representation has since been extended to non-Gaussian resources \cite{dellanno2007continuous} and to realistic imperfections such as detection efficiency, non-unit displacement gain and channel loss \cite{dellanno2010realistic}, and has been applied to entanglement swapping \cite{dellanno2018nongaussian,wang2024continuous}.
Building on this line, we have previously generalized the representation to multi-mode non-Gaussian operations \cite{he2024performance}. We have also used it to describe teleportation through cluster states \cite{he2025enhancing} and gate teleportation on cluster states \cite{he2026enhancing}.

The remaining task is to extend this to arbitrary polynomials in the ladder operators products, coherent superpositions, and mixed orderings, rather than the individual operations treated in the references above. 
The density matrix $\hat{\rho}$ could in principle provide the CF. 
In practice, however, this route requires a truncated Hilbert space. After a non-Gaussian operation, the state occupies an unbounded range of Fock states. Any numerical evaluation from $\hat{\rho}$ therefore introduces a truncation. The resulting CF is only approximate, and the error in the fidelity is hard to bound. The CF must instead be computed analytically, directly from the operation.

As the major contribution of this work,
we develop a characteristic-function framework for general non-Gaussian operations, that is, arbitrary polynomials in the ladder operators applied to a zero-mean Gaussian state. The polynomial may have an arbitrary ordering. It may be a cascaded product or a coherent superposition. The result is a closed form in multi-index Hermite polynomials. A three-term recurrence evaluates each term in a time linear in the number of ladder operators. The operated state remains Gaussian multiplied by a polynomial. The non-Gaussianity is therefore carried by a finite list of coefficients rather than by a truncation of the Hilbert space. The fidelity integral then reduces to a finite sum of Gaussian moments, evaluated without numerical quadrature.

We then apply the formalism to the Vaidman--Braunstein--Kimble (VBK) protocol \cite{vaidman1994teleportation,braunstein1998teleportation} with a TMSV resource distributed over two lossy links. 
We derive the analytical solution to the fidelity for a coherent-state input. This fidelity depends on the input state and does not isolate the operation. 
As such, we also benchmark the protocol utilizing a response ratio proposed in our previous work, that characterizes the operation independently of the input state. 
We compare cascaded and non-diagonal ladder-operator operations, examine two truncation directions of the noiseless linear amplifier, and check the characteristic-function evaluation against a truncated Fock-space calculation.
The framework shows that adding more ladder operations raises the mean photon number but scales the photon-number distribution suboptimally. The fidelity gain is therefore limited. It also shows that the gain alone does not decide the outcome, and that retaining the vacuum component matters.

The remainder of this work is as follows.
Section~\ref{sec:cfrep} develops the CF representation for arbitrary ladder-operator polynomials. 
Section~\ref{sec:tp} applies it to teleportation over the two lossy links.
Section~\ref{sec:results} presents and discusses the results. 
Section~\ref{sec:con} concludes our work.

\textit{Notations}.
Vectors and matrices are denoted by bold letters.
For $z\in\mathbb{C}$, $\mathrm{Re}{\{z\}}=z_\mathrm r$ and $\mathrm{Im}{\{z\}}=z_\mathrm i$ {denote the real and imaginary parts, respectively, and $z^*$ is the complex conjugate}.
The Wirtinger derivatives are defined as ${\partial}/{\partial z}= \left({\partial}/{\partial z_\mathrm r}-i{\partial}/{\partial z_\mathrm i}\right)/2$
and
${\partial}/{\partial z^*}=\left({\partial}/{\partial z_\mathrm r}+i{\partial}/{\partial z_\mathrm i}\right)/2$.
Matrix transpose is denoted by $(\cdot)^T$ and conjugate transpose by $(\cdot)^\dagger$.
{Vacuum noise is normalized to one shot-noise unit, with} $\hbar=2$.
The single-mode squeezing operator is $\hat{S}(r)=\mr{e}^{\frac{r}{2}(\hat{a}^2-\hat{a}^{\dagger 2})}$.
The single-mode displacement operator is defined by $\hat{D}(\lambda)=\mr{e}^{\lambda\hat{a}^\dagger-\lambda^*\hat{a}}$. The multi-mode Weyl operator is defined by $\hat{D}(\bm{\xi})=\mr{e}^{i\hat{\bm{x}}\bm{\Omega}\bm{\xi}}$.
The matrix $\bm\Omega_0=[0,1;-1,0]$ is the symplectic matrix and $\bm\Omega=\bm{I}_K\otimes\bm\Omega_0$.
Here $\bm{I}_K$ is the $K$-by-$K$ identity matrix.
The quadrature operators $\hat{x}$, $\hat{p}$ and the ladder operators $\hat{a}$, $\hat{a}^\dagger$ satisfy
$\hat{x}=\hat{a}+\hat{a}^\dagger$ and
$\hat{p}=i(\hat{a}^\dagger-\hat{a})$.

\begin{figure*}[!t]
	\centering
	\includegraphics[width=0.95\linewidth]{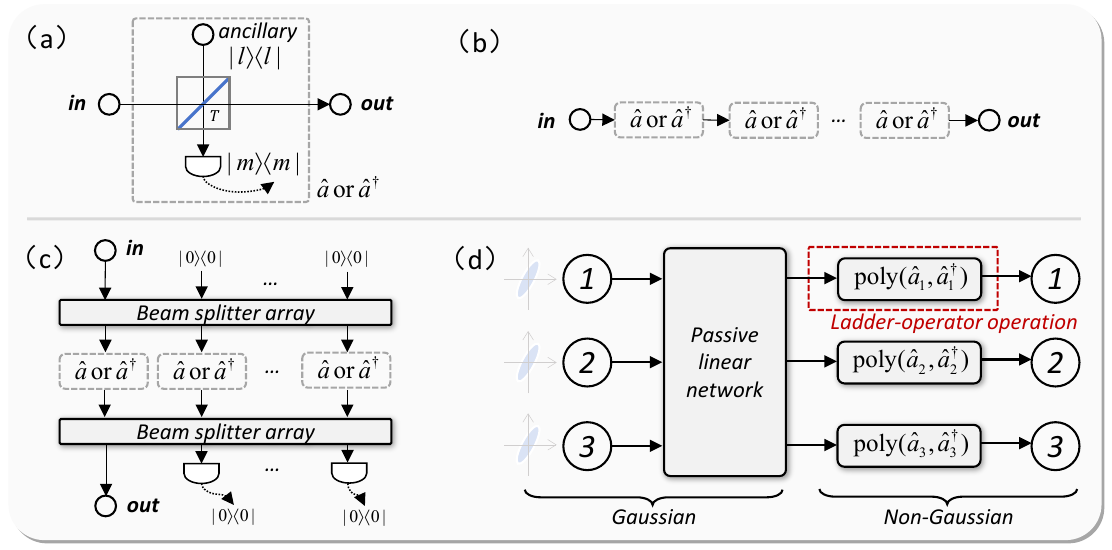}
	\caption{(a) Heralded implementation of a single ladder-operator operation. The signal mode is mixed with an ancillary Fock state $\ket{l}$ at a beam splitter of transmissivity $T<1$, and a photon-number-resolving detection of $m$ photons in one output port heralds the operation. (b) and (c) Two possible implementations of ladder-operator operations. A cascaded sequence of $\hat{a}$ or $\hat{a}^{\dagger}$ operations on a single mode is shown in (b), and a beam-splitter-array arrangement with auxiliary vacuum modes in (c). (d) Application of a polynomial ladder-operator operation $\mathrm{poly}(\hat{a}_i,\hat{a}_i^{\dagger})$ to every mode of a three-mode Gaussian state after a passive linear network.}
	\label{fig:diag1}
\end{figure*}

\section{Characteristic-function representation of ladder-operator polynomials for non-Gaussian operations}\label{sec:cfrep}

\subsection{Preliminary}
{We begin with the simplest case of a non-Gaussian operation.}
Photon subtraction ($\hat{a}^n$, $n\in\mathbb{N}$) and photon addition ($\hat{a}^{\dagger n}$, $n\in\mathbb{N}$) are two elementary non-Gaussian operations, and both have been shown to improve the teleportation fidelity for certain input states.
They are implemented by mixing the signal mode with an ancillary Fock state $\ket{l}$ at a beam splitter of transmissivity $T<1$, followed by photon-number-resolving detection of $m$ photons in one of the output ports (Fig.~\ref{fig:diag1}a)~\cite{dakna1998photonadded}.
The detection heralds the operation, with $(l,m)=(0,n)$ corresponding to $n$-photon subtraction and $(l,m)=(n,0)$ to $n$-photon addition.

In the Schr\"odinger picture, this operation is described by the operator,
\begin{equation}\label{eq:Ksubadd}
	\begin{aligned}
		\hat{K}_{0\to m}&=\frac{\sqrt{1-T}^{m}}{\sqrt{T}^m\sqrt{m!}}\,\hat{a}^{m}\,\sqrt T^{\hat n},\\
		\hat{K}_{l\to 0}&=\frac{(-1)^{l}\sqrt{1-T}^{l}}{\sqrt{l!}}\,\hat{a}^{\dagger l}\,\sqrt T^{\hat n},
	\end{aligned}
\end{equation}
for photon subtraction and photon addition, respectively.

Each operator factors into a constant that fixes the success probability, a ladder operator, and an operator of noiseless linear attenuation. The last factor is Gaussian and reduces to the identity as $T\rightarrow1$. In this work we take this limit unless stated otherwise, and drop the constant. The two operations are then represented by $\hat{a}^n$ and $\hat{a}^{\dagger n}$. 

Let $\hat{\rho}$ {denote the density operator of a state.}
Performing photon subtraction $\hat{a}_i^n$ on the {$i$-th} mode of $\hat{\rho}$
produces a non-Gaussian state $\hat{\rho}_{\textrm{nG}}$. {This operation maps the state as}
\begin{equation}\label{eq:nGrho}
	\hat{\rho}\rightarrow\hat\rho_{\textrm{nG}}=
	\frac{1}{\mathrm{tr}\{\hat{a}_i^n\hat{\rho}\hat{a}_i^{\dagger n}\}}
	\hat{a}_i^n\hat{\rho}\hat{a}_i^{\dagger n},
\end{equation}
where $\hat{a}_i$ is replaced {by} $\hat{a}_i^\dagger$ for photon addition. For state $\hat{\rho}$, we define the CF as 
\begin{equation}
	\bigchi(\bm\lambda)=\operatorname{tr}\left\{\hat{\rho}\hat{D}(\bm{\lambda})\right\},
\end{equation}
with $\bm\lambda=[\lambda_1,\dots,\lambda_K]^T\in\mathbb{C}^{K}$. {Using} the identities
\begin{equation}\label{eq:onepaps}
	\begin{aligned}			
		&\mathrm{tr}\{\hat{a}_i\hat{\rho}\hat{D}(\bm\lambda)\}=
		-\mathrm{e}^{-\frac{|\lambda_i|^2}{2}}\frac{\partial}{\partial \lambda_i^*}
		\left[\mathrm{e}^{\frac{|\lambda_i|^2}{2}}\bigchi(\bm\lambda)\right],\\
		&\mathrm{tr}\{\hat{\rho}\hat{a}_i^\dagger\hat{D}(\bm\lambda)\}=
		\mathrm{e}^{-\frac{|\lambda_i|^2}{2}}\frac{\partial}{\partial \lambda_i}
		\left[\mathrm{e}^{\frac{|\lambda_i|^2}{2}}\bigchi(\bm\lambda)\right],\\
		&\mathrm{tr}\{\hat{a}_i^\dagger\hat{\rho}\hat{D}(\bm\lambda)\}=
		\mathrm{e}^{\frac{|\lambda_i|^2}{2}}\frac{\partial}{\partial \lambda_i}
		\left[\mathrm{e}^{-\frac{|\lambda_i|^2}{2}}\bigchi(\bm\lambda)\right],\\
		&\mathrm{tr}\{\hat{\rho}\hat{a}_i\hat{D}(\bm\lambda)\}=
		-\mathrm{e}^{\frac{|\lambda_i|^2}{2}}\frac{\partial}{\partial \lambda_i^*}
		\left[\mathrm{e}^{-\frac{|\lambda_i|^2}{2}}\bigchi(\bm\lambda)\right],
	\end{aligned}
\end{equation}
the transformation in Eq.~\eqref{eq:nGrho} {takes the equivalent CF form}
\begin{equation}\label{eq:partialchi}
	\begin{aligned}
		\bigchi(\bm\lambda)\rightarrow
		\bigchi_{\textrm{nG}}(\bm\lambda)={}&\frac{1}{\mathcal{N}}
		(-1)^n\mr{e}^{t\frac{|\lambda_i|^2}{2}}\\
		&\times\frac{\partial^{2n}}{\partial\lambda_i^n\partial\lambda_i^{*n}}
		\mr{e}^{-t\frac{|\lambda_i|^2}{2}}\bigchi(\bm\lambda),
	\end{aligned}
\end{equation}
where
$\mathcal{N}$ is a normalization constant {and} $t=-1$ for photon subtraction {while} $t=1$ for photon addition.

{We restrict attention to Gaussian input states.}
A zero-mean $K$-mode Gaussian state with covariance matrix $\bm{\Gamma}$ {(referring to the quadratures) has the CF}
\begin{equation}
	\bigchi_{\textrm{res}}(\bm\lambda)=\mr{e}^{-\frac{1}{2}\tilde{\bm\lambda}^\dagger
		\tilde{\bm{\Gamma}}\tilde{\bm\lambda}},
\end{equation}
where 
$\tilde{\bm\lambda}=[\lambda_1, {\lambda_1}^*,\dots,\lambda_K,{\lambda_K}^*]^T$ is the augmented vector of $\bm\lambda$. 
The matrices are $\tilde{\bm{\Gamma}}=\bm{Z}\bm{J}\bm{\Gamma}\bm{J}^\dagger\bm{Z}$, 
$\bm{Z}=\bm{I}_K\otimes[1,0;0,-1]$ and 
$\bm{J}=\bm{I}_K\otimes[1,i;1,-i]/2$, 
with $\bm{I}_K$ the $K$-by-$K$ identity matrix.
Using Eq.~(\ref{eq:partialchi}), it has been shown in our previous work that $\bigchi_{\textrm{nG}}(\bm\lambda)$ {takes a polynomial-Gaussian product form \cite{he2024performance},
\begin{equation}\label{eq:pvcf}
	\begin{aligned}			
		\bigchi_{\textrm{nG}}(\bm\lambda)=&\frac{(-1)^
			{|\bm{{n}}|}}{\mathcal{N}}
		H_{\bm{\tilde{n}}}
		\left(\bm{X}\tilde{\bm\Gamma}^-
		\tilde{\bm\lambda};-\frac{1}{2}\bm{X}\tilde{\bm\Gamma}^-\right)\bigchi_\textrm{res}(\bm\lambda),
	\end{aligned}
\end{equation}
where 
$\bm{n}=\left[n_1,n_2,\dots,n_{K}\right]$,
$\tilde{\bm{n}}=\bm{n}\otimes[1,1]$,
{$|\bm{\bm{{n}}}|=\sum_{i=1}^{K}n_i$},
{$\tilde{\bm\Gamma}^-=\tilde{\bm\Gamma}-\bm{I}_{2K}/2$ is the modified covariance matrix, and}
$\bm{X}=\bm{I}_K\otimes[0,1;1,0]$. {The normalization constant is}
\begin{equation}
	\mathcal{N}=(-1)^{|\bm{{n}}|}H_{\bm{\tilde{n}}}
	\left(\bm{0};-\frac{1}{2}\bm{X}\tilde{\bm{\Gamma}}^-\right),
\end{equation}
{where} $H_{\bm{n}}(\bm{x};\bm{M})$ {denotes the generalized multi-index, multi-variable Hermite polynomial defined by the generating function}
\begin{equation}\label{eq:hermitedef}
	\sum_{\bm{n}=0}^\infty
	\left(\prod_{i=1}^{2K}\frac{u_i^{n_i}}{n_i!}\right)
	H_{\bm{n}}(\bm{x};\bm{M})=
	\mr{e}^{{\bm{u}^T\bm{M}\bm{u}}+\bm{x}^T\bm{u}},
\end{equation}
{with} 
$\bm{n}\in \mathbb{N}^{2K}$,
$\bm{M}$ {a} symmetric $2K$-by-$2K$ parameter matrix, $\bm{x}\in\mathbb{C}^{2K}$ {the} variable vector, and $\bm{u}\in\mathbb{C}^{2K}$ {the vector whose elements are} $u_i$.

{An explicit expression for the Hermite polynomials follows from the generating function in Eq.}~\eqref{eq:hermitedef}. {It is, however, more computationally efficient to use the recurrence relation}
\begin{equation}
	\begin{aligned}
		H_{\bm{n}+\bm{e}_i}(\bm{x};\bm{M})={}&
		x_iH_{\bm{n}}(\bm{x};\bm{M})\\
		&+2\sum_{j=1}^{2K}M_{i,j}n_j
		H_{\bm{n}-\bm{e}_j}(\bm{x};\bm{M}),
	\end{aligned}
\end{equation}
where $\bm{e}_i$ {is the unit vector along the $i$-th direction and the $n_j$ are the elements of} the vector $\bm{n}-\bm{e}_j$. 
{This relation improves both the speed and the accuracy of} $H_{\bm{n}}(\bm{x};\bm{M})$ {compared with a direct evaluation of the analytical expression.}
{The gain is particularly pronounced in high-dimensional settings, that is, for large $K$ and large} $\bm{n}$.

{In what follows we generalize the above result to arbitrary polynomials in the ladder operators.}

\subsection{The characteristic-function representation for generalized non-Gaussian operation}\label{sec:3}

{The general case reduces to one monomial block, because a polynomial is a finite
sum of blocks and the CF of a sum is the sum of the CFs.}

\begin{theorem}\label{thm1}
Let $\hat\rho$ be a density operator for a Gaussian state with zero mean and associated CF $\bigchi_\mathrm{res}(\bm\lambda)$, then the un-normalized CF of the operated state ${\hat{A}_{\bm n_1}}^{\dagger}\hat{A}_{\bm n_2}
\hat\rho
{\hat{A}_{\bm n_4}}^{\dagger}\hat{A}_{\bm n_3}$ has the closed-form solution 
\begin{equation}\label{eq:chinGanalysical}
	\begin{aligned}
		\bigchi(\bm\lambda)={}&
		(-1)^{|\bm{{n}}_1+\bm{{n}}_4|}
		\sum_{\bm{p\leqslant\bm{\tilde{m}}}}
		\frac{\bm{\tilde{m}}!}{\bm p! (\bm{\tilde{m}} -\bm p)!}\\
		&\times H_{\bm{\tilde{m}}-\bm p}\left(\bm X\tilde{\bm\lambda};-\frac{1}{2}\bm X\right)\\
		&\times H_{\bm{\tilde{k}}+\bm p}
		\left(\bm{X}\tilde{\bm\Gamma}^-
		\tilde{\bm\lambda};-\frac{1}{2}\bm{X}\tilde{\bm\Gamma}^-\right)\\
		&\times\bigchi_\mathrm{res}(\bm\lambda),
	\end{aligned}
\end{equation}
where
$\bm{\tilde{m}}=\bm{n}_1\otimes[1,0]+\bm{n}_3\otimes[0,1]$,
$\bm{\tilde{k}}=\bm{n}_4\otimes[1,0]+\bm{n}_2\otimes[0,1]$,
{$|\bm{n}_1+\bm{n}_4|$ denotes the sum of the elements of} $\bm{{n}}_1$ and $\bm{{n}}_4$.
The summation over $\bm p$ is {element-wise}, and the vector factorial is $\bm{p}!=\prod_i p_i!$.
\end{theorem}

\begin{proof}
Let 
$\bigchi(\bm\lambda)=\mathrm{tr}
\left\{{\hat{A}_{\bm n_1}}^{\dagger}\hat{A}_{\bm n_2}
\hat\rho
{\hat{A}_{\bm n_4}}^{\dagger}\hat{A}_{\bm n_3}
\hat{D}(\bm{\lambda})\right\}
$,
using the identities in Eq.~(\ref{eq:onepaps}), $\bigchi(\bm\lambda)$ can be written as
\begin{equation}\label{eq:generalnGCF}
	\bigchi(\bm\lambda)=
	(-1)^{|\bm{{n}}_2+\bm{{n}}_3|}
	O_{\bm{\tilde{m}}}^{+}
	O_{\bm{\tilde{k}}}^{-}
	\bigchi_\mathrm{res}(\bm\lambda),
\end{equation}
where
\begin{equation}\label{eq:Opm}
	O_{\bm{\tilde{m}}}^{\pm}=
	\mr{e}^{\pm\frac{|\bm\lambda|^2}{2}}
	\bm{D}^{\bm{\tilde{m}}}
	\mr{e}^{\mp\frac{|\bm\lambda|^2}{2}},
\end{equation}
for each $\bm{\lambda}$, $O_{\bm{\tilde{m}}}^{\pm}$
is the multivariate differential operator,
and $|\bm\lambda|^2=\sum_i |\lambda_i|^2$,
\begin{equation}
	\bm{D}^{\bm{\tilde{m}}}=\frac{\partial^{(m_1+m_2+\cdots m_{2K})}}
	{\partial\lambda_1^{m_1}\partial\lambda_1^{*m_2}\cdot
		\partial\lambda_2^{m_3}\partial\lambda_2^{*m_4}\cdots
		\partial\lambda_K^{m_{2K-1}}\partial\lambda_K^{*m_{2K}}}.
\end{equation}
Eq.~\eqref{eq:generalnGCF} can be {rewritten} as
\begin{equation}\label{eq:nGmid}
	\begin{aligned}
		\bigchi(\bm\lambda)={}&
			(-1)^{|\bm{{n}}_2+\bm{{n}}_3|}
		\mr{e}^{\frac{|\bm\lambda|^2}{2}}\\
		&\times
		\sum_{\bm{p\leqslant\bm{\tilde{m}}}}
		\frac{\bm{\tilde{m}}!}{\bm p! (\bm{\tilde{m}} -\bm p)!}
		\left[\bm{D}^{\bm{\tilde{m}} -\bm p}
		\mr{e}^{-|\bm\lambda|^2}\right]\\
		&\times
		\left[\bm{D}^{\bm{\tilde{k}}+\bm p}
		\mr{e}^{\frac{|\bm\lambda|^2}{2}}
		\bigchi_\mathrm{res}(\bm\lambda)\right].
	\end{aligned}
\end{equation}
{Here the general Leibniz rule has been used. The scope of the differential
operators has changed. Each derivative now acts only on the factor in its own
bracket, $\bm{D}^{\tilde{\bm m}-\bm p}$ on $\mr{e}^{-|\bm\lambda|^2}$ and
$\bm{D}^{\tilde{\bm k}+\bm p}$ on
$\mr{e}^{|\bm\lambda|^2/2}\bigchi_\mathrm{res}(\bm\lambda)$, rather than on the
whole product, as in Eq.~\eqref{eq:generalnGCF}.}
Applying the identity
\begin{equation}\label{eq:partialh}
	\begin{aligned}	
		&\frac{\partial^{\sum_{i=1}^{2K}n_i}}{\prod_{i=1}^{2K}(\partial x_i)^{n_i}}
		\mr{e}^{-\frac{1}{2}\bm{x}^T\bm{M}\bm{x}}\\
		&\hskip 5pt=(-1)^{|\bm{n}|}
		 H_{\bm{n}}
		 \left(\bm{M}\bm{x};-\frac{1}{2}\bm{M}\right)
		 \mr{e}^{-\frac{1}{2}\bm{x}^T\bm{M}\bm{x}},
	\end{aligned}
\end{equation}
 to the two brackets of Eq.~\eqref{eq:nGmid},
with $\bm M=\bm X$ and $\bm M=\bm X\tilde{\bm\Gamma}^-$, respectively. The
term of index $\bm p$ acquires the factor
$(-1)^{|\tilde{\bm m}-\bm p|+|\tilde{\bm k}+\bm p|}$,
which is independent of $\bm p$ and can be taken outside the sum.
Multiplying it by the prefactor of Eq.~\eqref{eq:generalnGCF} gives
$(-1)^{|\bm n_2+\bm n_3|}(-1)^{|\bm n_1 + \bm n_2 + \bm n_3 + \bm n_4|}=(-1)^{|\bm n_1+\bm n_4|}$, that
is, the prefactor of Eq.~\eqref{eq:chinGanalysical}. Using also
$|\bm\lambda|^2=\tfrac12\tilde{\bm\lambda}^\dagger\bm I_{2K}\tilde{\bm\lambda}$,
one obtains Eq.~\eqref{eq:chinGanalysical}.

\end{proof}

{Theorem}~\ref{thm1} is the elementary block of the construction. 
Its four indices are not independent for physical implementation.
For single ladder operators on both sides, $\bm n_1=\bm n_3=\bm 0$, and  $\bm n_2=\bm n_4$, {Theorem}~\ref{thm1} reduces to Eq.~\eqref{eq:pvcf} up to its normalization constant. 
{The normalization is obtained by setting $\bm\lambda=\bm 0$ in
Eq.~\eqref{eq:chinGanalysical}. 
The resulting number is the
trace of $\hat A^\dagger_{\bm n_1}\hat A_{\bm n_2}\hat\rho\hat A^\dagger_{\bm n_4}\hat A_{\bm n_3}$,
and dividing Eq.~\eqref{eq:chinGanalysical} by it gives the normalized CF.}

\begin{corollary}\label{cor:opposite}
	For the operated state of the opposite form
	${\hat{A}_{\bm n_1}}\hat{A}_{\bm n_2}^{\dagger}
	\hat\rho
	{\hat{A}_{\bm n_4}}\hat{A}_{\bm n_3}^{\dagger}$, the un-normalized CF is
	\begin{equation}\label{eq:chinGopanalysical}
		\begin{aligned}
			\bigchi(\bm\lambda)={}&
			(-1)^{|\bm{{n}}_2+\bm{{n}}_3|}
			\sum_{\bm{p\leqslant\bm{\tilde{m}}}}
			\frac{\bm{\tilde{m}}!}{\bm p! (\bm{\tilde{m}} -\bm p)!}\\
			&\times H_{\bm{\tilde{m}}-\bm p}
			\left(-\bm X\tilde{\bm\lambda};\frac{1}{2}\bm X\right)\\
			&\times H_{\bm{\tilde{k}}+\bm p}
			\left(\bm{X}\tilde{\bm\Gamma}^+
			\tilde{\bm\lambda};-\frac{1}{2}\bm{X}\tilde{\bm\Gamma}^+\right)\\
			&\times\bigchi_\mathrm{res}(\bm\lambda),
		\end{aligned}
	\end{equation}
	where
	$\bm{\tilde{m}}=\bm{n}_3\otimes[1,0]+\bm{n}_1\otimes[0,1]$,
	$\bm{\tilde{k}}=\bm{n}_2\otimes[1,0]+\bm{n}_4\otimes[0,1]$, and
	$\tilde{\bm\Gamma}^+=\tilde{\bm\Gamma}+\bm{I}_{2K}/2$.

\end{corollary}

\begin{proof}
	$\hat A_{\bm n_1}$ and $\hat A_{\bm n_3}^\dagger$ now select the
	operator $O^-$, while $\hat A_{\bm n_2}^\dagger$ and $\hat A_{\bm n_4}$
	select $O^+$, so that Eq.~\eqref{eq:generalnGCF} is replaced by its
	mirror image
	\begin{equation}\label{eq:generalnGCFopp}
		\bigchi(\bm\lambda)=(-1)^{|\bm n_1+\bm n_4|}
		O^-_{\bm{\tilde{m}}}\,
		O^+_{\bm{\tilde{k}}}\,
		\bigchi_{\rm res}(\bm\lambda),
	\end{equation}
	where again $O^{\pm}$ are the operators of Eq.~\eqref{eq:Opm}. The general
	Leibniz rule applied to the outer factor gives
	\begin{equation}\label{eq:nGmidopp}
		\begin{aligned}
			O^-_{\bm{\tilde{m}}}		\left[O^+_{\bm{\tilde{k}}}\,
			\bigchi_{\rm res}(\bm\lambda)\right]={}&
			\mr{e}^{-\frac{|\bm\lambda|^2}{2}}
			\sum_{\bm p\leqslant\bm{\tilde{m}}}
			\frac{\bm{\tilde{m}}!}{\bm p!(\bm{\tilde{m}}-\bm p)!}\\
			&\times\left[\bm D^{\bm{\tilde{m}}-\bm p}\mr{e}^{|\bm\lambda|^2}\right]
			\left[\bm D^{\bm{\tilde{k}}+\bm p}
			\mr{e}^{-\frac{|\bm\lambda|^2}{2}}\chi_{\rm res}(\bm\lambda)\right],
		\end{aligned}
	\end{equation}
	that is, Eq.~\eqref{eq:nGmid} with the two brackets exchanged and the sign
	of the first exponent reversed. Since
	$\mr{e}^{-\frac{|\bm\lambda|^2}{2}}\bigchi_{\rm res}
	=\mr{e}^{-\frac{1}{2}\tilde{\bm\lambda}^\dagger\tilde{\bm\Gamma}^{+}\tilde{\bm\lambda}}$,
	Eq.~\eqref{eq:partialh} with $\bm M=-\bm X$ and
	$\bm M=\bm X\tilde{\bm\Gamma}^{+}$ yields
	$(-1)^{|\bm{\tilde{m}}-\bm p|}
	H_{\bm{\tilde{m}}-\bm p}\big(-\bm X\tilde{\bm\lambda};\frac{1}{2}\bm X\big)$
	and
	$(-1)^{|\bm{\tilde{k}}+\bm p|}
	H_{\bm{\tilde{k}}+\bm p}\big(\bm X\tilde{\bm\Gamma}^{+}\tilde{\bm\lambda};
	-\frac{1}{2}\bm X\tilde{\bm\Gamma}^{+}\big)$, respectively.
	Collecting the signs,
	$(-1)^{|\bm n_1+\bm n_4|+|\bm{\tilde{m}}+\bm{\tilde{k}}|}=(-1)^{|\bm n_2+\bm n_3|}$, one recovers
	Eq.~\eqref{eq:chinGopanalysical}.
\end{proof}

Compared with {Theorem}~\ref{thm1}, the pairs in {Corollary}~\ref{cor:opposite}
$(\bm n_1,\bm n_3)$ and $(\bm n_2,\bm n_4)$ exchange their roles. The
first bracket carries $\mr{e}^{|\bm\lambda|^2}$ rather than
$\mr{e}^{-|\bm\lambda|^2}$, so that both the matrix and the argument of its
Hermite polynomial change sign.
{Theorem}~\ref{thm1} and {Corollary}~\ref{cor:opposite} both return
$\bigchi_{\rm res}(\bm\lambda)$. When $\bm n_1=\bm n_3=\bm 0$, the two-sided
addition $\hat A_{\bm n_2}^{\dagger}\hat\rho\hat A_{\bm n_4}$ has
$\bm{\tilde{m}}=\bm 0$, so that the sum in
Eq.~\eqref{eq:chinGopanalysical} collapses to $\bm p=\bm 0$ and the CF reduces
to the single Hermite polynomial
$(-1)^{|\bm n_2|}H_{\bm{\tilde{k}}}
\big(\bm X\tilde{\bm\Gamma}^{+}\tilde{\bm\lambda};
-\frac{1}{2}\bm X\tilde{\bm\Gamma}^{+}\big)\bigchi_{\rm res}(\bm\lambda)$.}

A more general result holds for a product of $N$ stages.

\begin{corollary}\label{cor:cascade}
	For an operator in the $N$-stage product form,
	$\hat A_{\bm n_N}^{\dagger}\hat A_{\bm n_{N-1}}\cdots\hat A_{\bm n_1}$.
	Each stage contributes one of the $O^{\pm}$ of
	Eq.~\eqref{eq:Opm}, the choice depending on whether the stage is a
	subtraction or an addition. The CF
	is the ordered product
	$\bigchi_{\rm nG}(\bm\lambda)
	=O^{\sigma_N}_{\tilde{\bm n}_N}\cdots
	O^{\sigma_1}_{\tilde{\bm n}_1}\bigchi_{\rm res}(\bm\lambda)$,
	with $\sigma_i=\pm$, $\tilde{\bm n}_i=\bm n_i\otimes[1,1]$, where the order of the factors follows the order of the stages.
\end{corollary}

\begin{proof}
	Each stage acts as a ladder operator on the left of $\hat\rho$ and its adjoint
	on the right. The identities of Eq.~\eqref{eq:onepaps} convert the pair into
	one $O^{\pm}$, exactly as in the first step of the proof of
	{Theorem}~\ref{thm1}. Composing the $N$ stages multiplies the $N$ operators
	in the order in which they act, and no identity beyond
	Eq.~\eqref{eq:onepaps} is required.
\end{proof}

The corollary describes the cascaded arrangements of Fig.~\ref{fig:diag1}(b) and
Fig.~\ref{fig:diag1}(c). In (b) the stages act one after another, and each of
them brings a factor of noiseless linear attenuation, the last factor of
Eq.~\eqref{eq:Ksubadd}. An $N$-stage product therefore carries $N$ such factors.
The beam-splitter array of Fig.~\ref{fig:diag1}(c) realizes the same ladder
operations with auxiliary vacuum modes and largely avoids this repeated
attenuation, since the attenuation is applied once rather than once per
stage. Cascaded operations of this kind can also be combined across modes,
which gives the multimode arrangement of Fig.~\ref{fig:diag1}(d).

{Evaluating the product stage by stage with the general Leibniz rule, as in the
proof of {Theorem}~\ref{thm1}, splits each derivative into a part acting on a
Gaussian factor and a part acting on the state. The derivatives of the
Gaussian factors are again absorbed into the Hermite polynomials
$H_{\bm{n}}(\bm{x};\bm{M})$ of Eq.~\eqref{eq:hermitedef}. The result is a chain
of $N-1$ nested sums over multi-indices whose number of terms grows by about one
order of magnitude per stage, so that it remains tractable only for $N$
small.}

{It is therefore preferable to rewrite the operation in normal order, so that
each monomial of $\hat O$ acts as a single block on the left of $\hat\rho$ and its
adjoint on the right, and a single Leibniz step suffices for it.}

\begin{corollary}\label{cor:normal}
	Let the operation be $\hat O\hat\rho\hat O^{\dagger}$ with $\hat O$ written
	in normal order, $\hat O=\sum_j c_j\hat a^{\dagger\bm\nu_j}\hat a^{\bm\mu_j}$.
	Each pair of monomials $(j,k)$ then contributes one block of
	{Theorem}~\ref{thm1} with
	$(\bm n_1,\bm n_2,\bm n_4,\bm n_3)
	=(\bm\nu_j,\bm\mu_j,\bm\mu_k,\bm\nu_k)$ and coefficient $c_jc_k^{*}$, so
	that the CF of the operated state is a finite sum of blocks of
	{Theorem}~\ref{thm1} and at most two differentiations $\bm D$ are required
	for each of them.
\end{corollary}

\begin{proof}
	In normal order the pair of monomials $(j,k)$ acts as a single block,
	$\hat A^\dagger_{\bm\nu_j}\hat A_{\bm\mu_j}\hat\rho\hat A^\dagger_{\bm\mu_k}\hat A_{\bm\nu_k}$,
	and {Theorem}~\ref{thm1} gives its CF. The un-normalized CF of
	a finite sum is the sum of the CFs of its terms.
\end{proof}

{As a concrete case, take $\hat O=(\hat a\hat a^\dagger)^M$, for which
$\hat a\hat a^\dagger=\hat n+1$. The normally ordered monomials are
$(\hat a^{\dagger})^{j}\hat a^{j}=(\hat n)_j$, where $(\hat n)_j$ denotes the
falling factorial, so that the expansion of $(\hat n+1)^M$ reads
\begin{equation}\label{eq:nlaexp}
	(\hat n+1)^M=\sum_{j=0}^{M}c_j(\hat a^{\dagger})^{j}\hat a^{j},
\end{equation}
where
\begin{equation}\label{eq:nlacoeff}
	c_j=\sum_{k=j}^{M}\binom{M}{k}S(k,j),
\end{equation}
with $S(k,j)$ the Stirling number of the second kind. The first three cases are
$\hat n+1=\hat a^{\dagger}\hat a+1$,
$(\hat n+1)^2=(\hat a^{\dagger})^2\hat a^2+3\hat a^{\dagger}\hat a+1$ and
$(\hat n+1)^3=(\hat a^{\dagger})^3\hat a^3+7(\hat a^{\dagger})^2\hat a^2
+6\hat a^{\dagger}\hat a+1$. For $M=1$ the operated state is
\begin{equation}\label{eq:nlaM1}
	(\hat n+1)\hat\rho(\hat n+1)=
	\hat\rho+\hat\rho\hat a^{\dagger}\hat a+
	\hat a^{\dagger}\hat a\hat\rho+
	\hat a^{\dagger}\hat a\hat\rho\hat a^{\dagger}\hat a,
\end{equation}
whose four terms are the blocks of {Theorem}~\ref{thm1} with
$(\bm n_1,\bm n_2,\bm n_4,\bm n_3)$ equal to $(0,0,0,0)$, $(0,0,1,1)$,
$(1,1,0,0)$ and $(1,1,1,1)$, so that the CF follows from
Eq.~\eqref{eq:chinGanalysical} without further derivation. For general $M$ the
number of blocks is $(M+1)^2$, each of them evaluated by a single Leibniz
step.}
The CF of the operated state is the sum of the blocks with their coefficients
$c_jc_k^{*}$. It is un-normalized as in Eq.~\eqref{eq:chinGanalysical}, so its
normalization is obtained as for a single block, by dividing the sum by its
value at $\bm\lambda=\bm 0$, which equals
$\operatorname{tr}\{\hat O\hat\rho\hat O^\dagger\}$.

So far the initial state has been Gaussian. The approach is not restricted to
that case, and applies to any state that can be expressed as a finite polynomial
in the ladder operators acting on a Gaussian state.
A Fock state provides a simple example. Since $\ket{n} \propto (\hat{a}^{\dagger})^{n}\ket{0}$, it is a monomial in the
creation operators acting on the vacuum. 
An arbitrary ladder-operator operation
applied to $\ket{n}$ is then absorbed into this polynomial, so that its
characteristic function follows from the present formalism.
More complicated example includes the photon subtracted two-mode-squeezed Fock state as studied in a recent work \cite{ankita2026phase}.
A Gaussian state with nonzero mean is not excluded either, although the identities
of Eq.~\eqref{eq:onepaps} and the resulting blocks would have to be re-derived
for a displaced state.

In what follows we apply this representation to teleportation over lossy links.

\section{CV {teleportation} over lossy channels}\label{sec:tp}

{\sloppy We consider the VBK protocol, the first
CV teleportation scheme \cite{vaidman1994teleportation},
later generalized in Ref.~\cite{braunstein1998teleportation}.\par}

\begin{figure}
	\centering
	\includegraphics[width=0.99\linewidth]{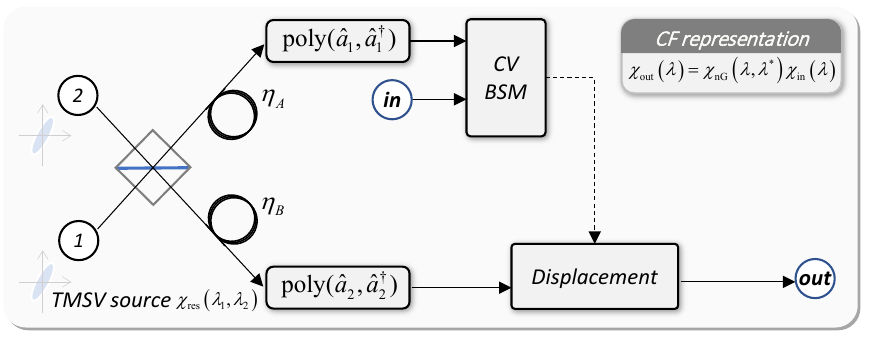}
	\caption{Schematic of the VBK teleportation protocol with a two-mode squeezed vacuum (TMSV) resource. The TMSV state $\bigchi_{\mathrm{res}}(\lambda_1,\lambda_2)$ is generated at a station placed between Alice and Bob, and its two modes are distributed to Alice and Bob as modes~1 and~2 through two lossy channels of transmissivities $\eta_A$ and $\eta_B$, respectively. A non-Gaussian ladder-operator operation is then applied to each mode. Alice performs a CV Bell-state measurement between the input mode and mode~1, whose outcomes are sent to Bob through a classical channel, where Bob applies a displacement to mode~2 to recover the input state.}
	\label{fig:diag2}
\end{figure}

We assume that the TMSV state
$\bigchi_{\mathrm{res}}(\lambda_1,\lambda_2)$ is generated at a station placed
between Alice and Bob, and that modes~1 and~2 are subsequently transmitted to
Alice and Bob through two lossy channels with transmissivities $\eta_A$ and
$\eta_B$, respectively (Fig.~\ref{fig:diag2}). The essential reason for placing the source in the
middle is that propagation loss degrades the shared correlation in a way that is
multiplicative in the transmissivities of the two links, whereas the noise that
each link adds to its own mode accumulates additively, so that for a given total
loss the balanced configuration damages the resource least \cite{lund2009continuous}. A mid-point source
is therefore at once the realistic network configuration and the most
favorable, hence fair, benchmark. The single-ended arrangements are
recovered as the limits in which one of the two links is perfect.

The initial TMSV state between modes~1 and~2 is fully characterized by the
squeezing parameter $r$. It is zero-mean Gaussian and has the covariance matrix
\begin{equation}
	\bm\Gamma_0 = \begin{bmatrix}
		\cosh 2r\, \bm I_2 & \sinh 2r\, \bm Z\\[2pt]
		\sinh 2r\, \bm Z & \cosh 2r\, \bm I_2
	\end{bmatrix}.
\end{equation}
The covariance matrix of the distributed TMSV state evolves as
{\setlength{\arraycolsep}{1pt}\medmuskip=0mu\thickmuskip=1mu
\begin{equation}\label{eq:cm_lossy}
	\bm\Gamma_0\rightarrow
	\bm\Gamma=
	\begin{bmatrix}
		(\eta_A\cosh2r + 1-\eta_A)\bm I_2 & \sqrt{\eta_A\eta_B}\sinh2r\bm Z\\[2pt]
		\sqrt{\eta_A\eta_B}\sinh2r\bm Z & (\eta_B\cosh2r + 1-\eta_B)\bm I_2
	\end{bmatrix}.
\end{equation}}
The distributed state is then subjected to a non-Gaussian operation that is
performed offline on both modes, such that the resulting state serves as the
resource state for teleportation only if the operation succeeds. Since the
operation follows the state distribution, its success probability is evaluated on the
distributed state and decreases with the link loss.

During teleportation, Alice couples the input mode (carrying the input state)
with mode~1 on a balanced beam splitter. The $p$ quadrature of one output mode
and the $q$ quadrature of the other are measured with two homodyne detectors.
The measurement outcomes are sent to Bob via a lossless classical channel. Upon
receiving them, Bob applies a displacement operation to mode~2. In the limit of
infinite squeezing of the resource state and $\eta_A=\eta_B=1$, mode~2 reproduces the input
mode.

The relation between the input and output modes of the VBK protocol is
conveniently expressed in the CF formalism~\cite{marian2006continuous},
\begin{equation}\label{eq:tpinandout}
	\bigchi_{\mathrm{out}}(\lambda) =
	\bigchi_{\textrm{nG}}(\lambda, \lambda^*)
	\bigchi_{\mathrm{in}}(\lambda),
\end{equation}
where $\bigchi_{\mathrm{in}}(\lambda)$ is the CF of the input mode,
$\bigchi_{\mathrm{out}}(\lambda)$ is the CF of the output mode averaged over
Alice's measurement outcomes, and $\bigchi_{\textrm{nG}}(\lambda_1, \lambda_2)$ is the CF of
the non-Gaussian resource state.

The performance of the teleportation can be measured by the fidelity between the
input and the output modes, which quantifies the closeness of their
CFs~\cite{chizhov2002continuous},
\begin{equation}\label{eq:fidelitycf}
	\mathcal{F} = \frac{1}{\pi} \int d^2 \lambda\,
	\bigchi_\mathrm{in}(-\lambda)
	\bigchi_\mathrm{out}(\lambda),
\end{equation}
where $d^2\lambda :=d\lambda\extp d\lambda^*$ with $\extp$ the normalized exterior product.

The fidelity defined in Eq.~\eqref{eq:fidelitycf}, however, is a single number obtained after averaging over Alice's measurement outcomes for one particular input state. It therefore characterizes the input as much as it characterizes the operation. The same operation that raises the fidelity for one class of input states can lower it for another, and fidelities obtained for different input ensembles are not directly comparable. A quantity that describes the operation itself, independently of what is teleported, is therefore desirable.
\begin{equation}\label{eq:responseratio}
	\mathcal{H}(\lambda)=\frac{\bigchi_{\textrm{nG}}(\lambda,\lambda^*)}{\bigchi_{\mathrm{res}}(\lambda,\lambda^*)}.
\end{equation}
In terms of $\mathcal{H}(\lambda)$, Eq.~\eqref{eq:tpinandout} now reads
\begin{equation}\label{eq:tpinandoutR}
	\bigchi_{\mathrm{out}}(\lambda)=\mathcal{H}(\lambda)\,\bigchi_{\mathrm{res}}(\lambda,\lambda^*)\,\bigchi_{\mathrm{in}}(\lambda),
\end{equation}
which separates the operation, the channel and the input into three factors. Because both $\bigchi_{\mathrm{res}}(\lambda,\lambda^*)$ and $\bigchi_{\textrm{nG}}(\lambda,\lambda^*)$ are  bounded by unity, $\mathcal{H}(\lambda)>1$ at a given $\lambda$ means that the operation reduces the distortion caused by the channel at that point, whereas $\mathcal{H}(\lambda)>1$ for all $\lambda$ means that the fidelity is improved for any input state. If $\mathcal{H}>1$ only on part of the $\lambda$ plane, whether the fidelity increases depends on how the input state weights that region, which is precisely the input dependence that a single value of $\mathcal{F}$ conceals.

The response ratio therefore provides a criterion that is independent of the input state. It can be used to compare different non-Gaussian operations, including those whose fidelities, evaluated for different inputs, would suggest the opposite order. For the lossy links considered in this section the same construction applies, with $\bigchi_{\mathrm{res}}$ now the characteristic function of the resource after the two channels, so that $\mathcal{H}$ isolates the effect of the operation from that of the loss.

\section{Results and discussion}\label{sec:results}
\begin{figure*}[!t]
	\centering
	\includegraphics[width=1\linewidth]{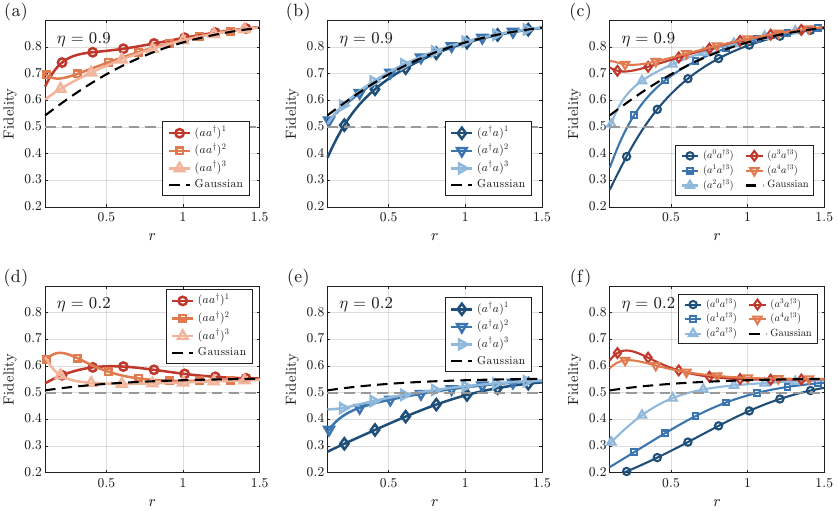}
	\caption{Coherent-state teleportation fidelity $\mathcal{F}$ as a function of the squeezing $r$ of the TMSV resource, for the non-Gaussian operations considered in this work. The two channels have equal transmissivity, and the same operation is applied to both modes after the channels. (a) and (d) Cascaded $(\hat a\hat a^\dagger)^M$ with $M=1,2,3$. (b) and (e) Cascaded $(\hat a^\dagger\hat a)^M$ with $M=1,2,3$. (c) and (f) $\hat a^m\hat a^{\dagger n}$ with the addition fixed at $n=3$ and $m=0,1,2,3,4$. Cool colors mark the operations with $m<n$ and warm colors those with $m\geqslant n$. The top row corresponds to $\eta=0.9$ and the bottom row to $\eta=0.2$, with the value of $\eta$ marked in each panel. The black dashed curves show the Gaussian reference and the gray dashed line marks the classical limit $\mathcal{F}=1/2$.}
	\label{fig:fig2x3}
\end{figure*}
Before discussing specific operations, we note that the fidelity of
Eq.~\eqref{eq:fidelitycf} can be obtained analytically for every operation
considered here. By {Theorem}~\ref{thm1} and {Corollary}~\ref{cor:normal}, the
characteristic function of the operated resource is a finite sum of blocks, that
is, a Gaussian multiplied by a polynomial whose degree is fixed by the order of
the operation. We take a coherent state as the input in what follows, the
usual benchmark for continuous-variable teleportation. Its characteristic
function is a Gaussian of known width, so the integrand of the fidelity
reduces to that polynomial multiplied by a Gaussian, and the integral becomes a
finite set of Gaussian moments. The same procedure applies whenever
$\bigchi_{\rm in}(-\lambda)\bigchi_{\rm in}(\lambda)$ is a finite sum of polynomials
times Gaussians, which includes displaced, squeezed and Fock states. The
coefficients of the polynomial follow exactly by interpolation at a number of
nodes fixed by its degree, and
the moments are given in closed form by Wick's theorem. The fidelity is
therefore a finite sum, evaluated without numerical quadrature. For operations
that leave the state phase covariant, a one-dimensional interpolation
suffices.

In what follows, we consider the symmetric scenario in which the losses of the two channels are equal ($\eta_A=\eta_B=\eta$) and the same operation is applied to both modes after transmission through the channels.
As a first example, we investigate the cascaded photon addition followed by subtraction, $(\hat{a}_1\hat{a}_1^\dagger\hat{a}_2\hat{a}_2^\dagger)^M$. This is a product of $2M$ single-operator stages in the sense of {Corollary}~\ref{cor:cascade}. Its core operation $\hat{a}\hat{a}^\dagger$ has been shown to act as a noiseless linear amplifier with gain $2$ for weak input states~\cite{ralph2009nondeterministic,gagatsos2014heralded,zhang2018photon}.
For completeness we also consider the reversed sequence, cascaded photon subtraction followed by addition.
 
Fig.~\ref{fig:fig2x3} collects the results. Two representative values of the
transmissivity are considered, $\eta=0.9$ and $\eta=0.2$. In (a) and (d) the cascaded
addition-subtraction sequence improves on the Gaussian resource at both
transmissivities. In (b) and (e) the reversed sequence stays close to
the reference at high transmissivity and falls below it at low transmissivity.
The order of the two elementary operations, rather than the number of
stages, decides the sign of the effect. The improvement is not monotonic in
the order. In (a) the single stage is the best of the cascaded sequences,
while in (d) the advantage of the higher orders disappears, since the
additional stages raise the mean photon number only at the price of a stronger noise penalty.

\begin{figure*}[!t]
	\centering
	\includegraphics[width=1\linewidth]{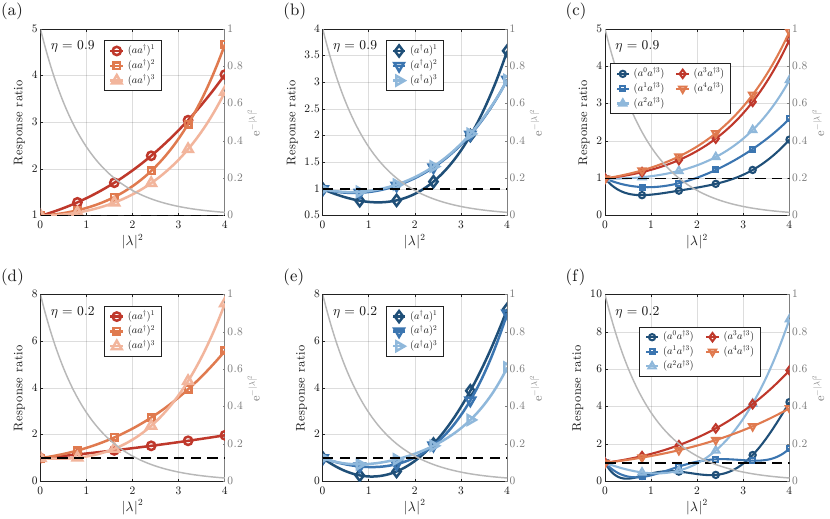}
	\caption{Response ratio $\mathcal{H}$ of Eq.~\eqref{eq:responseratio} as a function of $|\lambda|^{2}$ at $r=0.25$. (a) and (d) Cascaded $(\hat a\hat a^\dagger)^M$ with $M=1,2,3$. (b) and (e) Cascaded $(\hat a^\dagger\hat a)^M$ with $M=1,2,3$. (c) and (f) $\hat a^m\hat a^{\dagger n}$ with the addition fixed at $n=3$ and $m=0,1,2,3,4$. Cool colors mark the operations with $m<n$ and warm colors those with $m\geqslant n$. The top row corresponds to $\eta=0.9$ and the bottom row to $\eta=0.2$. The dashed line marks $\mathcal{H}=1$. The gray curve on the right axis is the weight $\chi_{\rm in}(-\lambda)\chi_{\rm in}(\lambda)=\mr{e}^{-|\lambda|^{2}}$ that a coherent-state input places on the $\lambda$ plane, and it indicates the region that dominates the coherent-state fidelity.}
	\label{fig:response}
\end{figure*}

These operations are diagonal in the photon-number basis. Acting on the TMSV state,
they change the weights of the components without moving them, so that the state
remains in the symmetric subspace. Both addition and subtraction rescale the
photon-number distribution and raise the mean photon number of the resource, and
this gain is the origin of the improvement in fidelity. The gain alone, however,
does not decide the outcome. An operation that removes
the vacuum component raises noise that offsets the gain. This is what distinguishes the
operations that improve the fidelity from those that do not. A filter that vanishes on the vacuum, such as
$(\hat a^\dagger\hat a)^N$, removes the vacuum component. The operator
$(\hat a\hat a^\dagger)^N=(\hat n+1)^N$ keeps it, and its normally ordered expansion is given in Eq.~\eqref{eq:nlaexp}.

For the non-diagonal
operation $\hat a^m\hat a^{\dagger n}$, whose resource CF follows from
{Corollary}~\ref{cor:opposite} with $\bm n_1=\bm n_3=[m,m]$ and
$\bm n_2=\bm n_4=[n,n]$, the sign of $n-m$ plays the same
role. For $m<n$ the distribution is shifted upward, the vacuum is removed, and the noise penalty offsets the gain. For $m\geqslant n$ a vacuum component survives, and the penalty is avoided. This is the pattern of Fig.~\ref{fig:fig2x3} (c) and (f). 

The operations discussed above are probabilistic.
For heralded $m$-photon
subtraction on a state $\hat\rho$, Eq.~\eqref{eq:Ksubadd} gives
\begin{equation}\label{eq:psucc}
	P_{\rm succ}=\frac{(1-T)^m}{T^m m!}\operatorname{tr}\!\left\{
	\hat a^m \sqrt T^{\hat n}\hat\rho\, \sqrt T^{\hat n}\hat a^{\dagger m}\right\}.
\end{equation}
For $T$ large, $\sqrt T^{\hat n}\approx1$, so that the trace
reduces to the normalization constant of Eq.~\eqref{eq:pvcf}.
A similar conclusion holds also for photon addition.
For a cascade of photon-subtraction and photon-addition stages, the prefactor is the product of the prefactors of the individual stages.
The success probability is not a property of the operator alone. A given
polynomial in the ladder operators admits many decompositions into ladder
operations, and $P_{\rm succ}$ depends on the optical circuit chosen to
realize it. In the comparison below we therefore take the conditional fidelity
as the figure of merit, and use Eq.~\eqref{eq:psucc} only to estimate the order
of magnitude of the cost. For the operations of Fig.~\ref{fig:fig2x3} the order ranges from one to seven, so this cost grows by several orders of magnitude across the figure.

The fidelity in Fig.~\ref{fig:fig2x3} is a single number for a given input and averages over the measurement outcomes. The response ratio of Eq.~\eqref{eq:responseratio} keeps the same information as a function of $\lambda$, so that the comparison does not depend on the input state. Since $\mathcal H(\lambda)$ is real and equals unity at $\lambda=0$, its deviation from unity is controlled by the first coefficients of the expansion in $|\lambda|^{2}$. For a phase-covariant operation $\mathcal H$ depends on $\lambda$ only through $|\lambda|^{2}$, and the region where it exceeds unity is the region where the operation reduces the distortion of the channel.

For a given input the fidelity weights this ratio. Fig.~\ref{fig:response} shows
$\mathcal{H}$ at $r=0.25$. Whatever the operation, $\mathcal{H}$ rises above
unity at large $|\lambda|^{2}$, so every non-Gaussian operation considered here
corrects the channel far from the origin. Near $|\lambda|^{2}=0$ the two color
families separate, the warm curves starting at or above unity and the cool ones
dipping below it near $|\lambda|^{2}=1$. The weight
$\chi_{\rm in}(-\lambda)\chi_{\rm in}(\lambda)=\mr{e}^{-|\lambda|^{2}}$ of a
coherent state, drawn as the gray curve, is concentrated in exactly that region.
The cool operations therefore lower the response where the coherent-state fidelity is decided.
This is the origin of their reduced fidelity in Fig.~\ref{fig:fig2x3}.

\begin{figure}[!t]
	\centering
	\includegraphics[width=\linewidth]{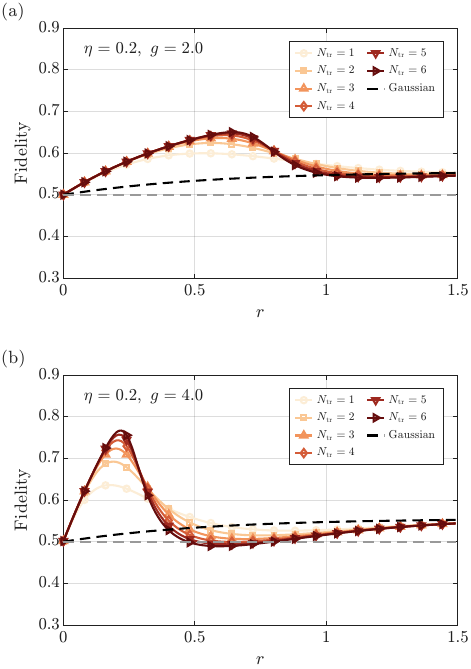}
	\caption{Coherent-state teleportation fidelity $\mathcal{F}$ as a function of the squeezing $r$ of the TMSV resource for the truncated noiseless linear amplifier. Both channels have transmissivity $\eta=0.2$ and the same operation is applied to both modes after the channels. Order-$N_{\rm tr}$ truncation $\hat O^{(g)}_{N_{\rm tr}}$ of Eq.~\eqref{eq:nlatrunc}, with $N_{\rm tr}=1,\dots,6$, at (a) $g=2.0$ and (b) $g=4.0$. At $N_{\rm tr}=1$ and $g=2$ the operator is $\hat a\hat a^\dagger$, so that the corresponding curve coincides with $M=1$ of Fig.~\ref{fig:fig2x3}(d). Light to dark colors mark increasing $N_{\rm tr}$. The black dashed curves show the Gaussian reference and the gray dashed line marks the classical limit $\mathcal{F}=1/2$.}
	\label{fig:nla_trunc2}
\end{figure}

The operations considered so far improve the fidelity mostly by raising the mean
photon number of the resource, and the reshaped photon-number distribution is not
optimal. The ideal noiseless linear amplifier has been shown to enhance the
entanglement after distribution~\cite{ralph2009nondeterministic,gagatsos2014heralded,zhang2018photon},
while a physical amplifier must be truncated. A truncated amplifier is a finite
polynomial in the ladder operators, so the present framework can analyze it.
The noiseless linear amplifier of
gain $g$ has the exact normal-ordered form
\begin{equation}\label{eq:nlaexact}
	\hat g^{\hat n}=\sum_{j=0}^{\infty}\frac{(g-1)^{j}}{j!}
	(\hat a^{\dagger})^{j}\hat a^{j},
\end{equation}
since $(\hat a^{\dagger})^{j}\hat a^{j}=(\hat n)_j=j!\binom{\hat n}{j}$ and
$\sum_{j}\binom{n}{j}(g-1)^{j}=g^{n}$, where $(\hat n)_j$ is the falling factorial defined above. Truncating Eq.~\eqref{eq:nlaexact} at
order $N_{\rm tr}$ defines
\begin{equation}\label{eq:nlatrunc}
	\hat O^{(g)}_{N_{\rm tr}}=\sum_{j=0}^{N_{\rm tr}}\frac{(g-1)^{j}}{j!}
	(\hat a^{\dagger})^{j}\hat a^{j},
\end{equation}
which truncates in the order direction instead. The two truncations give different operators. At $g=2$ the first order of Eq.~\eqref{eq:nlatrunc} is
$\hat O^{(2)}_{1}=\hat a\hat a^{\dagger}$, so that the cascaded family
of Fig.~\ref{fig:fig2x3}(a) is the $M$-fold product $[\hat O^{(2)}_{1}]^{M}$,
whereas Eq.~\eqref{eq:nlatrunc} at $N_{\rm tr}=M$ approximates the amplifier
itself to order $M$. Comparing the two is therefore a comparison of truncation
schemes rather than of operations of different complexity.

Fig.~\ref{fig:nla_trunc2} fixes the gain and varies only the
truncation. At small $g$ a small order already saturates the result. At $g=4$ the
coefficients $(g-1)^{j}/j!$ of Eq.~\eqref{eq:nlaexact} decay more slowly, and the
same order does not suffice. The truncation error is largest where the operation
acts most strongly and decreases at large $r$, where the loss already limits the
fidelity.

The fidelity is not monotonic in $r$ either, and the fall is shared by all
orders. At fixed $g$ the fidelity peaks at a squeezing that decreases as $g$
grows, and then falls. Under loss the large-$g$ optimum therefore pairs with a
small squeezing \cite{mivcuda2012noiseless}, which is consistent with the conclusion that large squeezing is more sensitive to loss. The amplifier injects photons at a rate fixed by $g$, while the
resource supplies its own population at a rate fixed by $r$. The same terms that
produce the gain produce the noise once the resource populates the photon numbers
that Eq.~\eqref{eq:nlaexact} over-weights.

\begin{figure}[!t]
	\centering
	\includegraphics[width=\linewidth]{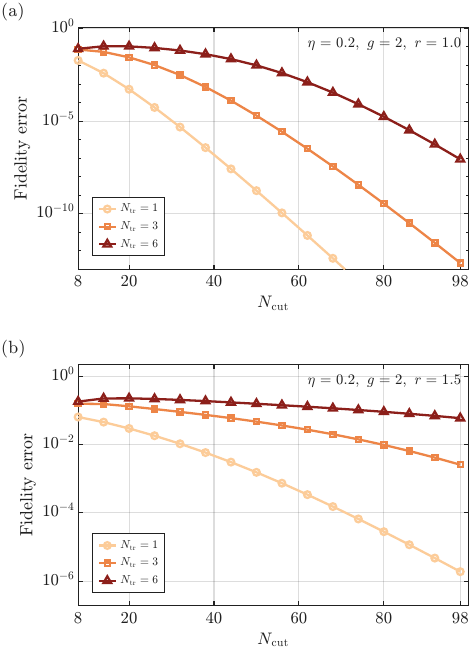}
	\caption{Deviation between the Fock-space and the characteristic-function evaluation of the coherent-state fidelity, for the truncated noiseless linear amplifier of Fig.~\ref{fig:nla_trunc2} at $\eta=0.2$ and $g=2$. The Fock calculation truncates the two-mode density matrix at a given number of levels per mode, applies the loss channel and the truncated operator, and evaluates the fidelity from the resulting density matrix. The exact value is the characteristic-function result. Light to dark colors correspond to $N_{\rm tr}=1$, $3$ and $6$. (a) $r=1.0$. (b) $r=1.5$.}
	\label{fig:fock_vs_exact}
\end{figure}

The two evaluations can be compared directly for the family of
Fig.~\ref{fig:nla_trunc2}. The Fock route builds the lossy TMSV in a truncated
basis, applies the beam-splitter Kraus operators of the two channels and the
truncated operator of Eq.~\eqref{eq:nlatrunc}, and obtains the fidelity from
the resulting density matrix. The analytic route uses the
characteristic function of Sec.~\ref{sec:cfrep} and the same fidelity integral. The two routes share every
element except the representation of the state, so their difference is due to
the truncation alone.

Fig.~\ref{fig:fock_vs_exact} shows the deviation as a function of the number
of levels retained per mode, for three truncation orders of the amplifier and
two squeezings. At $r=1.0$ the lowest order reaches machine precision at the
largest cutoff, and the third order falls below $10^{-12}$. The sixth order
still deviates by about $10^{-7}$ at that cutoff. At $r=1.5$ only the
lowest order approaches the exact value within the plotted range. The third
and sixth orders retain about $0.3\%$ and $6\%$ at the largest cutoff, and the
sixth order decreases linearly rather than exponentially. The pattern
follows the operator. Its eigenvalues grow as $n^{N_{\rm tr}}$, so the operated
state occupies photon numbers that lie beyond the cutoff, and the population
that is discarded grows with both the order of the operation and the squeezing
of the resource. A comparison that spans several orders therefore has no single
cutoff that is adequate for all of its curves, and the cutoff needed by the
highest order at the largest squeezing lies beyond what a two-mode Fock space
can hold at moderate memory. The characteristic-function evaluation has no such
parameter, and the agreement between the two routes in the regime where the Fock
space does converge confirms that it reproduces the same quantity.

Two cases lie outside the scope of this work. The operation $\hat a+\hat a^\dagger$ is covered by Theorem~\ref{thm1}, but it breaks the symmetry between the modes. The resulting spread over the two-mode Fock space lowers the fidelity~\cite{he2025enhancing}. A two-mode operation such as $\hat a+\hat b$ requires the modes to be brought together, which is impossible once they have been distributed through separate links.

\section{Conclusions}\label{sec:con}

We have developed a characteristic-function framework for general non-Gaussian
operations, that is, arbitrary ladder-operator polynomials acting on zero-mean
Gaussian states. The operated
state is a Gaussian multiplied by a polynomial, and the teleportation fidelity
over lossy links reduces to a finite sum of Gaussian moments, so the evaluation
requires neither numerical quadrature nor a Fock-space truncation. Applied to a
TMSV distributed through two equal-loss channels, it shows that the
addition-subtraction sequence improves on the Gaussian resource while the
reversed sequence does not. The improvement is not monotonic in the order, and
the non-diagonal operations obey the same rule. Adding more ladder
operations raises the mean photon number but scales the photon-number distribution
suboptimally, so the fidelity gain is limited. Notably, the fidelity gain is
not determined by the mean photon number alone. In the families examined,
operations that retain the vacuum component perform better.

The same framework makes the truncated noiseless linear amplifier analyzable. Truncating the cascade at a finite order and
truncating the normal-ordered expansion at a finite order are different schemes.
At small gain a small order already saturates the fidelity, while a larger gain
requires a higher order, and under loss the optimum moves to a smaller squeezing
as the gain grows. Since the exact operator is known here, the gap between
consecutive orders measures the truncation error directly. A truncated Fock-space
evaluation converges slowly at high orders and strong squeezing, whereas the
characteristic-function evaluation carries no cutoff parameter.

The response ratio locates the region of phase space in which each operation
acts favorably and shows that the operations which fail do so where the input
weight is largest. Since the success probability is fixed by the chosen
circuit, the conditional fidelity remains the figure of merit once the
implementation is specified. Extending the analysis to finite heralding
transmissivity, detector inefficiency and multimode resources is a natural
next step.
\section*{Acknowledgements}

This work was supported by the Hubei Provincial Natural Science Foundation of China (Grant No. 2025AFB327) and Postdoctor Project of Hubei Province (Grant No. 2024HBBHCXA049).

\bibliography{mybib}

\end{document}